\documentclass[journal]{IEEEtran}
\usepackage{amsmath,amssymb,amsfonts,mathtools}
\usepackage{amsthm}
\usepackage{cite}
\usepackage{xcolor}
\usepackage{graphicx}
\usepackage{array,booktabs,tabularx}
\allowdisplaybreaks
\newtheorem{assumption}{Assumption}
\newtheorem{theorem}{Theorem}
\newcommand{\RR}{\mathbb{R}}
\newcommand{\cD}{\mathcal{D}}

\newcommand{\cL}{\mathcal{L}}
\newtheorem{remark}{Remark}

\title{Adaptive Rejection of Multisinusoidal Disturbances with Time-Varying Amplitudes and Frequencies in a Class of Nonlinear Systems}
\author{M.~Reza~J.~Harandi}

\begin{document}
\maketitle
\begin{abstract}
Adaptive rejection of nonstationary multisinusoidal disturbances in nonlinear systems remains challenging when both amplitudes and frequencies are unknown and time varying. Existing approaches often rely on autonomous exosystems, strict Lyapunov conditions, or disturbance-parameter identification. This paper develops an adaptive rejection framework for a class of nonlinear multi-input systems subject to matched multisinusoidal disturbances with known upper bounds on the numbers of components. The amplitudes may be nonconvergent, while their variations and those of the frequencies satisfy distinct integrability conditions without requiring small variation rates. A stable filter and a frozen-time Sylvester identity yield a compact parameterization involving only frequency-dependent coefficients, without requiring an invertible Sylvester solution. An auxiliary dynamic extension ensures asymptotic state regulation and disturbance cancellation without persistent excitation, direct frequency estimation, or parameter-estimate convergence. The stability analysis accommodates non-strict nominal dissipation through a LaSalle-type invariance condition, providing regional convergence guarantees with conditions for global extension. For port-Hamiltonian systems, the extended closed loop admits an explicit port-Hamiltonian representation with additional parameter-variation terms, which reduces to an autonomous port-Hamiltonian system when the disturbance parameters are constant.
\end{abstract}

\section{Introduction}\label{sec:introduction}
Adaptive disturbance rejection is commonly addressed through internal-model constructions that exploit a finite-dimensional representation of the unwanted signal \cite{FrancisWonham1976}. For nonlinear plants, adaptive compensators have been developed for unknown sinusoidal disturbances \cite{Ding2007,HeHuang2026}. A complementary line of work investigates disturbance suppression in port-Hamiltonian (PH) systems and underactuated mechanics \cite{FergusonWuOrtega2020,RomeroNuno2026}. The dependence of the disturbance parameters on time introduces a further difficulty: an instantaneous internal model need not annihilate the signal, and time-dependent coordinate transformations introduce additional forcing terms.

Time-varying sinusoidal disturbances have been investigated for uncertain nonlinear systems via observers and disturbance attenuation \cite{Wen2020}, and for linear time-varying MIMO plants through adaptive output feedback \cite{StewartIoannou2026}. Adaptive stabilization with unknown sinusoidal model parameters is considered in \cite{Han2026}. These studies address different plant classes, uncertainty structures, and convergence objectives. In particular, accommodating nonstationary amplitudes and frequencies while retaining exact asymptotic input-disturbance cancellation for a nonlinear multi-input plant calls for a direct treatment of the time variation.

This paper considers matched multisinusoidal disturbances whose numbers of components are only upper bounded. A stable-filter representation and a frozen-time Sylvester identity produce a parameterization involving solely unknown frequency-dependent coefficients. The resulting dynamic feedback achieves state regulation and asymptotic input-disturbance cancellation without persistent excitation or parameter identification, under a nominal LaSalle-type invariance condition. For the PH subclass, the adaptive closed loop is also expressed in an extended energy form, with variation-induced forcing in the general case and an autonomous PH representation for constant disturbance parameters. Precise comparisons are given in Remark~\ref{rem:comparison} and Table~\ref{tab:comparison}.

\section{Problem Formulation and Preliminaries}
\label{sec:preliminaries}

\textit{Plant and nominal stabilization.}
Consider the nonlinear system subject to matched disturbances:
\begin{equation}\label{eq:plant}
	\dot x=f(x)+G(x)(u-d),
\end{equation}
where $x\in\RR^n$, $u,d\in\RR^m$, and $f$ and $G$ are known and sufficiently smooth on an open set $\cD\subseteq\RR^n$ containing the origin. The state $x$ is measured, whereas $d$ is unknown. We assume $f(0)=0$ and absorb any nominal stabilizing feedback into $f$.

Hereafter, channel $i$ refers to the $i$th input component $u_i$ and its associated matched disturbance $d_i$, $i=1,\ldots,m$.
The objective is to design a dynamic controller ensuring
\begin{equation}\label{eq:objectives}
	x(t)\to0,\qquad u(t)-d(t)\to0.
\end{equation}
We impose the following local stability condition on the nominal system $\dot x=f(x)$.

\begin{assumption}\label{as:nominal}
	There exist a positive-definite
	$V_0\in C^2(\cD;\RR_{\ge0})$,
	a continuous $W:\cD\to\RR_{\ge0}$, and $c>0$ such that
	\begin{equation}\label{eq:nominal-diss}
		\nabla V_0(x)^\top f(x)\le-W(x),
		\qquad x\in\cD.
	\end{equation}
	The sublevel set
	\begin{equation}\label{eq:omega-c}
		\mathcal O_c:=\{x\in\cD:V_0(x)\le c\}
	\end{equation}
	is compact and contained in $\cD$. The largest invariant subset of $\mathcal O_c\cap\{x:W(x)=0\}$ under $\dot x=f(x)$ is $\{0\}$.
\end{assumption}

Under Assumption~\ref{as:nominal}, the origin is asymptotically stable for the nominal system on $\mathcal O_c$, by LaSalle's invariance principle \cite[Sec.~4.2]{Khalil2002}.

\textit{Nonstationary multisinusoidal disturbances.}
For each channel $i=1,\ldots,m$, consider a disturbance of the form
\begin{align}\label{eq:disturbance}
	d_i(t)&=A_{i0}(t)+
	\sum_{k=1}^{R_i}
	\bigl[A_{ik}(t)\cos\phi_{ik}(t)
	+B_{ik}(t)\sin\phi_{ik}(t)\bigr],\\
	\dot\phi_{ik}(t)&=\omega_{ik}(t).\notag
\end{align}
Here, $R_i$ is a known upper bound on the number of sinusoidal components, with some coefficient pairs $(A_{ik},B_{ik})$ possibly identically zero. The variables $\phi_{ik}$ and $\omega_{ik}$ denote the instantaneous phase and angular frequency, respectively. All amplitudes and frequencies are unknown, and their magnitude bounds and rates of variation are not assumed known.

\begin{assumption}\label{as:disturbance}
	The amplitudes $A_{i0},A_{ik},B_{ik}$ are bounded and locally absolutely continuous, with
	\begin{equation}\label{eq:amp-class}
		\dot A_{i0},\dot A_{ik},\dot B_{ik}
		\in\cL_1+\cL_2.
	\end{equation}
	The frequencies $\omega_{ik}$ are bounded and locally absolutely continuous, with
	\begin{equation}\label{eq:freq-class}
		\dot\omega_{ik}\in\cL_1.
	\end{equation}
	All function spaces are defined over $[0,\infty)$.
\end{assumption}

The sum space $\cL_1+\cL_2$ consists of functions
$h=h_1+h_2$, where $h_1\in\cL_1$ and $h_2\in\cL_2$
\cite[Ch.~2]{BerghLofstrom1976}.
Condition~\eqref{eq:amp-class} allows bounded,
nonconvergent amplitudes and includes bounded monotone
amplitudes, whose derivatives belong to $\cL_1$.
In contrast, \eqref{eq:freq-class} guarantees convergence
of each frequency to a finite limit, without requiring
convergence of the accumulated phase difference.

\textit{Input-coordinate compatibility.}
Define 
\begin{align}\label{z}
	q_i&:=2R_i+1,\qquad \nu:=\sum_{i=1}^m q_i\\
	N&:=\operatorname{blockdiag}(e_{q_1},\ldots,e_{q_m})
	\in\RR^{\nu\times m},\nonumber
\end{align}
 where $e_{q_i}$ is the last
standard basis vector of $\RR^{q_i}$.
To obtain a filter realization in which the known control
input is canceled and the matched disturbance enters through
a prescribed constant matrix, we impose the following
input-coordinate compatibility condition.

\begin{assumption}\label{as:geometry}
	There exists a known continuously differentiable
	mapping $\beta:\cD\to\RR^\nu$ satisfying
	\begin{equation}\label{eq:geometry}
		\beta_x(x)G(x)=N,\qquad x\in\cD,
	\end{equation}
	where $\beta_x=\partial\beta/\partial x$.
\end{assumption}

\section{Adaptive Disturbance Rejection}\label{sec:main}

This section develops an adaptive disturbance-rejection
design for the nonlinear system in~\eqref{eq:plant}
and establishes its port-Hamiltonian specialization.
The nonlinear design is presented first, followed by
an analysis of the resulting closed-loop energy structure.

\subsection{Nonlinear Systems}\label{sec:nonlinear}

\textit{Stable-filter and adaptive-regressor construction.}
With $q_i$, $\nu$, and $N$ defined in~\eqref{z},
choose, for each channel, a monic Hurwitz polynomial
\begin{equation}\label{eq:hurwitz-poly}
	a_i(\lambda)=\lambda^{q_i}
	+\sum_{j=0}^{q_i-1}\alpha_{ij}\lambda^j.
\end{equation}
Let $M_i$ denote its controllable companion matrix,
with ones on the superdiagonal and
$[-\alpha_{i0},\ldots,-\alpha_{i,q_i-1}]$
as its last row. Setting $b_i=e_{q_i}$, define
\begin{equation}\label{eq:MN}
	M=\operatorname{diag}(M_1,\ldots,M_m).
\end{equation}
Thus, $M\in\mathbb R^{\nu\times\nu}$ is Hurwitz,
and $N=\operatorname{blockdiag}(b_1,\ldots,b_m)$
is the full-column-rank matrix introduced in~\eqref{z}.
For any $Q=Q^\top\succ0$, let $P=P^\top\succ0$
be the unique solution of
\begin{equation}\label{eq:lyap-P}
	M^\top P+PM=-Q.
\end{equation}

At each fixed time, define the frozen-time spectral
polynomial
\begin{equation}\label{eq:p}
	p_i(\lambda,t)=
	\lambda\prod_{k=1}^{R_i}
	\bigl(\lambda^2+\omega_{ik}^2(t)\bigr)
	=\lambda^{q_i}+\sum_{j=0}^{q_i-1}p_{ij}(t)\lambda^j.
\end{equation}
Its roots are the instantaneous oscillator eigenvalues
$0$ and $\pm\mathrm{i}\omega_{ik}(t)$.
For time-varying amplitudes or frequencies,
$p_i(\lambda,t)$ is generally not an annihilating
polynomial of $d_i(t)$; it instead characterizes
the instantaneous spectral structure.

Define
\begin{equation}\label{eq:psi}
	c_i^\top(t)=
	[\alpha_{i0}-p_{i0}(t),\ldots,
	\alpha_{i,q_i-1}-p_{i,q_i-1}(t)],
\end{equation}
and construct
\begin{equation}\label{eq:Psi}
	\Psi(t)=\operatorname{blockdiag}
	\bigl(c_1^\top(t),\ldots,c_m^\top(t)\bigr)
	\in\mathbb R^{m\times\nu}.
\end{equation}
Since $p_i(\lambda,t)$ contains only odd powers
of $\lambda$, all its even-indexed coefficients vanish.
Hence, the corresponding coefficients of $\Psi(t)$
are known, while its odd-indexed coefficients depend
on the unknown frequencies.

For an arbitrary $r\in\mathbb R^\nu$, partitioned as
$r=[r_1^\top,\ldots,r_m^\top]^\top$,
with $r_i\in\mathbb R^{q_i}$, define
\begin{align}\label{eq:kappa-phi}
	\kappa_i(r_i)
	&=\sum_{j=0}^{2R_i}\alpha_{ij}r_{i,j+1},\\
	\varphi_i(r_i)
	&=[r_{i,2},r_{i,4},\ldots,r_{i,2R_i}]^\top,\\
	\theta_i(t)
	&=-[p_{i1}(t),p_{i3}(t),\ldots,
	p_{i,2R_i-1}(t)]^\top.
\end{align}
Collect these quantities as
\begin{equation}\label{eq:Phi-theta}
	\begin{aligned}
		\kappa(r)&=[\kappa_1(r_1),\ldots,\kappa_m(r_m)]^\top,\\
		\Phi(r)&=\operatorname{diag}\Big(
		\big(\varphi_1(r_1)\big)^\top,\ldots,
		\big(\varphi_m(r_m)\big)^\top\Big),\\
		\theta(t)&=[\theta_1(t)^\top,\ldots,
		\theta_m(t)^\top]^\top.
	\end{aligned}
\end{equation}
By construction, the following exact linear
parameterization holds:
\begin{equation}\label{eq:regressor}
	\Psi(t)r=\kappa(r)+\Phi(r)\theta(t).
\end{equation}
Here, $\kappa(r)$ and $\Phi(r)$ are known functions,
whereas $\theta(t)$ contains only the unknown
frequency-dependent coefficients. In particular,
the coefficients $\alpha_{ij}$ are entirely absorbed
into the known term $\kappa(r)$ and require no
parameter estimation. Moreover,
$\Phi(r)\in\mathbb R^{m\times n_\theta}$ and
$\theta(t)\in\mathbb R^{n_\theta}$, where
$n_\theta=\sum_{i=1}^m R_i$.
Assumption~\ref{as:disturbance} further yields
\begin{equation}\label{eq:theta-regularity}
	\theta\in\mathcal L_\infty,
	\qquad
	\dot\theta\in\mathcal L_1.
\end{equation}
This parameterization provides a computable regressor
for adaptive compensation without requiring knowledge
of the disturbance frequencies or amplitudes.

\textit{Exosystem representation and Sylvester identity.}
The parameterization in~\eqref{eq:regressor} is linked
to the disturbance through a time-varying exosystem.
For each channel $i$, define
\begin{equation}\label{eq:exo-channel}
\begin{aligned}
v_i(t)&=\bigl[1,\cos\phi_{i1},\sin\phi_{i1},\ldots,\\
&\qquad\cos\phi_{iR_i},\sin\phi_{iR_i}\bigr]^\top,\\
\mathcal A_i(t)&=[A_{i0},A_{i1},B_{i1},\ldots,\\
&\qquad A_{iR_i},B_{iR_i}],\\
\Omega_i(t)&=\operatorname{blockdiag}\bigl(0,\omega_{i1}J_2,\\
&\qquad\ldots,\omega_{iR_i}J_2\bigr).
\end{aligned}
\end{equation}
where time arguments in the bracketed expressions are suppressed, and $J_2=\bigl[\begin{smallmatrix}
	0&-1\\
	1&0
\end{smallmatrix}\bigr]$.
Setting
\[
\begin{aligned}
	v&=[v_1^\top,\ldots,v_m^\top]^\top
	\in\mathbb R^\nu,\\
	\mathcal A(t)&=\operatorname{blockdiag}
	\bigl(\mathcal A_1(t),\ldots,\mathcal A_m(t)\bigr)
	\in\mathbb R^{m\times\nu},\\
	\Omega(t)&=\operatorname{blockdiag}
	\bigl(\Omega_1(t),\ldots,\Omega_m(t)\bigr)
	\in\mathbb R^{\nu\times\nu}.
\end{aligned}
\]
the disturbance admits the exact representation
\begin{equation}\label{eq:exosystem}
	\dot v=\Omega(t)v,\qquad d=\mathcal A(t)v.
\end{equation}
Since $\Omega^\top(t)=-\Omega(t)$, the exosystem
state $v(t)$ is bounded.

For each $t\ge0$, consider the Sylvester equation
\begin{equation}\label{eq:sylvester}
	T(t)\Omega(t)-MT(t)=N\mathcal A(t).
\end{equation}

Since $M$ is Hurwitz and $\Omega(t)$ is
skew-symmetric, their spectra are disjoint.
Thus, by the Sylvester theorem
\cite[Th.~2.4.4.1]{HornJohnson2013},
\eqref{eq:sylvester} admits a unique solution
$T(t)$ for each $t\ge0$.
 In particular,
$T(t)=\operatorname{blockdiag}
(T_1(t),\ldots,T_m(t))$, where
\begin{equation}\label{eq:T-explicit}
	T_i(t)=
	\begin{bmatrix}
		\rho_i(t)\\
		\rho_i(t)\Omega_i(t)\\
		\vdots\\
		\rho_i(t)\Omega_i^{q_i-1}(t)
	\end{bmatrix},
	\;
	\rho_i(t)=
	\mathcal A_i(t)\Big(a_i\big(\Omega_i(t)\big)\Big)^{-1},
\end{equation}
where $a_i(\Omega_i(t))$ denotes the matrix polynomial
obtained by evaluating~\eqref{eq:hurwitz-poly}
at $\Omega_i(t)$. Note that
the inverse exists because $a_i$ is Hurwitz.
Furthermore, $p_i(\Omega_i(t),t)=0$, and thus
\[
\begin{aligned}
	c_i^\top(t)T_i(t)
	&=\rho_i(t)
	\bigl[a_i(\Omega_i(t))-p_i(\Omega_i(t),t)\bigr]
	=\mathcal A_i(t).
\end{aligned}
\]
Consequently,
\begin{equation}\label{eq:sylvester-identity}
	\Psi(t)T(t)=\mathcal A(t).
\end{equation}
This identity remains valid for repeated
frequencies and vanishing disturbance amplitudes,
without requiring $T(t)$ to be nonsingular.
Moreover, the expression~\eqref{eq:T-explicit},
together with Assumption~\ref{as:disturbance},
ensures
\begin{equation}\label{eq:T-regularity}
	T\in\mathcal L_\infty,\qquad
	\dot T\in\mathcal L_1+\mathcal L_2.
\end{equation}
In other words,
since the bounded matrices $\Omega_i(t)$ have
spectra separated from the roots of $a_i$,
the mapping $(\mathcal A_i,\Omega_i)\mapsto T_i$
is smooth on the compact parameter range.
Consequently, for some constants $c_1,c_2>0$,
$\|\dot T\|\le
c_1\|\dot{\mathcal A}\|+
c_2\|\dot\Omega\|$ almost everywhere,
which, by Assumption~\ref{as:disturbance}, yields
\eqref{eq:T-regularity}.
Now, consider the disturbance-driven stable filter
\begin{equation}\label{eq:ideal-filter}
	\dot r=Mr+Nd,
\end{equation}
whose implementable realization will be incorporated
into the proposed controller. Defining
\begin{equation}\label{delta}
\delta:=r-Tv.
\end{equation}
 and using
\eqref{eq:exosystem} and~\eqref{eq:sylvester}
gives
\begin{equation}\label{eq:delta-dynamics}
	\dot\delta=M\delta-\dot T v.
\end{equation}
Since $v\in\mathcal L_\infty$ and
$\dot T\in\mathcal L_1+\mathcal L_2$, write
$\dot T v=h_1+h_2$, with
$h_1\in\mathcal L_1$ and $h_2\in\mathcal L_2$.
The solution of~\eqref{eq:delta-dynamics} is

\begin{equation}\label{eq:delta-solution}
	\delta(t)=e^{Mt}\delta(0)
	-\int_0^t e^{M(t-\tau)}
	\bigl(h_1(\tau)+h_2(\tau)\bigr)\,d\tau.
\end{equation}
Since $M$ is Hurwitz, its transition matrix
decays exponentially and belongs to
$\mathcal L_1\cap\mathcal L_2$.
Young's convolution inequalities
\cite[Lemma~3.3.5]{IoannouSun1996}
then ensure $\delta\in\mathcal L_2\cap\mathcal L_\infty$.
Moreover, convolution with the exponentially
decaying kernel maps both $\mathcal L_1$ and
$\mathcal L_2$ inputs to signals vanishing at infinity.
Consequently,
\begin{equation}\label{eq:delta-properties}
	\delta\in\mathcal L_2\cap\mathcal L_\infty,
	\qquad
	\lim_{t\to\infty}\delta(t)=0.
\end{equation}
Combining~\eqref{eq:regressor} and
\eqref{eq:sylvester-identity} with
(\ref{delta}) and $d=\mathcal A v$ gives
\begin{equation}\label{eq:disturbance-parametrized}
	d=\kappa(r)+\Phi(r)\theta-\Psi\delta.
\end{equation}
Thus, the unknown disturbance is decomposed
into a linearly parameterized term and a
vanishing filter error, enabling adaptive
compensation without direct disturbance measurements.

The disturbance decomposition in~\eqref{eq:disturbance-parametrized}
leads to the following adaptive compensation scheme.

\begin{theorem}\label{th:nonlinear}\normalfont
	Suppose Assumptions~\ref{as:nominal}--\ref{as:geometry}
	hold. Let $M$, $P$, $\kappa$, and $\Phi$ be defined
	as above, and choose $K=K^\top\succ0$ and
	$\Gamma=\Gamma^\top\succ0$.
	Consider the dynamic controller
	\begin{equation}\label{eq:controller}
		\begin{aligned}
			\dot\xi&=Mz-\beta_x(x)f(x),\\
			\dot\chi&=M\chi+Nu,\\
			u&=\kappa(r)+\Phi(r)\hat\theta-Ks,\\
			\dot{\hat\theta}&=-\Gamma\Phi^\top(r)s,
		\end{aligned}
	\end{equation}
	where $\xi,\chi\in\mathbb R^\nu$,
	$\hat\theta\in\mathbb R^{n_\theta}$, and
	\begin{equation}\label{eq:auxiliary-variables}
		\begin{aligned}
			z&=\xi+\beta(x),\qquad r=\chi-z,\\
			s&=G^\top(x)\nabla V_0(x)+N^\top Pz.
		\end{aligned}
	\end{equation}
	Then, for all initial conditions satisfying the
	sufficient regional condition in
	Remark~\ref{rem:regional}, the closed-loop
	solution is forward complete, all plant and
	controller states remain bounded, and
	\begin{equation}\label{eq:main-convergence}
		\lim_{t\to\infty}x(t)=0,\qquad
		\lim_{t\to\infty}[u(t)-d(t)]=0.
	\end{equation}
\end{theorem}

\begin{remark}\label{rem:regional}\normalfont
	The convergence result is regional under
	Assumption~\ref{as:nominal}.
	To characterize a sufficient region of admissible
	initial conditions, let
	$\tilde\theta=\hat\theta-\theta$ and define
	\begin{equation}\label{eq:composite-lyap}
		\mathcal V=
		V_0(x)+\frac12z^\top Pz+
		\frac12\tilde\theta^\top\Gamma^{-1}\tilde\theta.
	\end{equation}
	Furthermore, set
	\begin{equation}\label{eq:variation-budgets}
		\begin{aligned}
			E_\delta&=
			\frac12\int_0^\infty
			\delta^\top\Psi^\top K^{-1}\Psi\delta\,dt,\\
			E_\theta&=
			\int_0^\infty
			\|\Gamma^{-1/2}\dot\theta\|\,dt.
		\end{aligned}
	\end{equation}

A sufficient condition for the claimed convergence is
\begin{equation}\label{eq:regional-condition}
	\sqrt{\mathcal V(0)+E_\delta}
	+\frac{E_\theta}{\sqrt2}<\sqrt c,
\end{equation}
where $c$ specifies the compact sublevel set
$\mathcal O_c$ in Assumption~\ref{as:nominal}.
	This estimate is generally conservative and
	serves as a theoretical certificate, since
	$E_\delta$ and $E_\theta$ depend on unknown
	disturbance quantities.
	If the nominal Lyapunov and invariance
	conditions hold globally, $V_0$ is radially
	unbounded, and the plant and compatibility
	conditions are valid on $\mathbb R^n$,
	the same controller achieves global
	asymptotic disturbance rejection for
	arbitrary finite initial conditions.
\end{remark}

\begin{proof}
	From~\eqref{eq:plant}, Assumption~\ref{as:geometry},
	and~\eqref{eq:controller}--\eqref{eq:auxiliary-variables}, the auxiliary variables
	satisfy
	\begin{equation}\label{eq:auxiliary-dynamics}
		\dot z=Mz+N(u-d),\qquad
		\dot r=Mr+Nd.
	\end{equation}
	Thus, $r$ realizes~\eqref{eq:ideal-filter}
	without requiring measurements of $d$.
	By~\eqref{eq:disturbance-parametrized},
	\begin{equation}\label{eq:compensation-error}
		u-d=\Phi(r)\tilde\theta-Ks+\Psi\delta.
	\end{equation}
	
	Using~\eqref{eq:nominal-diss},
	\eqref{eq:lyap-P}, and~\eqref{eq:auxiliary-dynamics},
differentiating~\eqref{eq:composite-lyap}
along the closed-loop trajectories yields
	\begin{align*}
		\dot{\mathcal V}
		\le{}
		-W(x)-\frac12z^\top Qz
		+s^\top(u-d)+\tilde\theta^\top\Gamma^{-1}
		(\dot{\hat\theta}-\dot\theta).
	\end{align*}
	Substituting~\eqref{eq:controller}
	and~\eqref{eq:compensation-error} yields
	\begin{align}\label{eq:lyap-bound}
		\dot{\mathcal V}\le{}&
		-W(x)-\frac12z^\top Qz-s^\top Ks
		\notag\\
		&+s^\top\Psi\delta
		-\tilde\theta^\top\Gamma^{-1}\dot\theta.
	\end{align}
	Applying Young's and Cauchy--Schwarz inequalities,
	and noting that
	$\|\Gamma^{-1/2}\tilde\theta\|^2\le2\mathcal V$,
	we obtain
	
	\begin{equation}\label{eq:lyap-inequality}
		\dot{\mathcal V}
		\le-D(x,z,s)+e(t)
		+\sqrt{2\mathcal V}\,h(t),
	\end{equation}
	where
	\begin{equation}\label{eq:proof-terms}
		\begin{aligned}
			D(x,z,s)&:=W(x)+\frac12z^\top Qz
			+\frac12s^\top Ks,\\
			e(t)&:=\frac12\delta^\top\Psi^\top
			K^{-1}\Psi\delta,\\
			h(t)&:=\|\Gamma^{-1/2}\dot\theta(t)\|.
		\end{aligned}
	\end{equation}
	By~\eqref{eq:delta-properties} and
	\eqref{eq:theta-regularity},
	$e\in\mathcal L_1$ and $h\in\mathcal L_1$.
	To establish the regional bound, introduce
	\[
	F(t):=\mathcal V(t)+\int_t^\infty e(\tau)\,d\tau.
	\]
Since $F\ge\mathcal V$, differentiation and
\eqref{eq:lyap-inequality} yield
	\[
	\dot F\le-D(x,z,s)+\sqrt{2F}\,h(t).
	\]
	Consequently, integration of the resulting inequality
	for $\sqrt F$ yields
	\begin{equation}\label{eq:regional-bound}
		\sqrt{\mathcal V(t)}
		\le\sqrt{F(t)}
		\le\sqrt{\mathcal V(0)+E_\delta}
		+\frac{E_\theta}{\sqrt2}.
	\end{equation}
Condition~\eqref{eq:regional-condition}, together
with~\eqref{eq:regional-bound}, guarantees
$V_0(x(t))<c$. Hence, $x(t)$ remains in
$\mathcal O_c$, while $z$ and $\tilde\theta$
are bounded. Since $\theta$ and $d$ are bounded,
the stability of~\eqref{eq:ideal-filter}
ensures $r\in\mathcal L_\infty$.
Consequently, $\hat\theta=\tilde\theta+\theta$,
$\xi=z-\beta(x)$, and $\chi=r+z$ are bounded.
The boundedness of $s$ and $u$ follows from
\eqref{eq:controller}--\eqref{eq:auxiliary-variables}.

Integrating~\eqref{eq:lyap-inequality}, using the
boundedness of $\mathcal V$ and
$e,h\in\mathcal L_1$, yields
\[
\int_0^\infty D(x,z,s)\,dt
\le \mathcal V(0)+E_\delta
+\sqrt{2\bar{\mathcal V}}E_\theta<\infty,
\]
where $\bar{\mathcal V}$ is an upper bound on
$\mathcal V(t)$. Since $Q,K\succ0$ and
$W(x)\ge0$, it follows that
\begin{equation}\label{eq:integrability}
	\int_0^\infty W(x(t))\,dt<\infty,
	\qquad z,s\in\mathcal L_2.
\end{equation}
The bounded closed-loop states imply bounded
$\dot x$, $\dot z$, $\dot r$, and
$\dot{\hat\theta}$. Thus, $z$ is uniformly
continuous and, by Barbalat's lemma
\cite[Lemma~8.2]{Khalil2002},
\begin{equation}\label{eq:z-convergence}
	\lim_{t\to\infty}z(t)=0.
\end{equation}
Under Assumption~\ref{as:disturbance},
the disturbance $d(t)$ is uniformly continuous.
Moreover, the boundedness of the controller
states and their derivatives ensures uniform
continuity of $u(t)$. Hence,
$\dot z=Mz+N(u-d)$ is uniformly continuous.
Since $z(t)$ converges, another application
of Barbalat's lemma gives $\dot z(t)\to0$.
Recalling that $N^\top N=I_m$, we obtain
\begin{equation}\label{eq:input-convergence}
	u(t)-d(t)=N^\top\bigl(\dot z(t)-Mz(t)\bigr)
	\longrightarrow0.
\end{equation}
Finally, the continuity of $W$ and boundedness
of $\dot x$ imply that $W(x(t))$ is uniformly
continuous. Therefore,~\eqref{eq:integrability}
and Barbalat's lemma yield $W(x(t))\to0$.
Since $u-d\to0$ and $G$ is bounded on
$\mathcal O_c$, the perturbation $G(x(t))(u(t)-d(t))$
vanishes asymptotically. Every accumulation
point of $x(t)$ therefore belongs to a complete
nominal trajectory contained in
$\mathcal O_c\cap\{x:W(x)=0\}$
\cite{Thieme1992}. By Assumption~\ref{as:nominal},
the only such point is the origin; hence $x(t)\to0$.
\end{proof}

\begin{remark}\label{rem:nonlinear-features}\normalfont
The construction does not require the Sylvester solution $T(t)$
to be nonsingular. Although $T$ is square under the exosystem
realization~\eqref{eq:exosystem}, a reduced realization containing
only the $\ell_i\le R_i$ actual harmonics in channel $i$ yields
$T_i\in\mathbb R^{q_i\times(2\ell_i+1)}$ without altering the
controller. The identity~\eqref{eq:sylvester-identity} remains
valid because the reduced exosystem satisfies the same frozen-time
spectral polynomial. Consequently, redundant or absent harmonics
pose no obstruction. The rejection result also does not require
persistent excitation or convergence of the frequency-dependent
parameter estimates.
\end{remark}

\begin{table*}[!t]
\caption{Representative adaptive disturbance-rejection results}
\label{tab:comparison}
\centering
\footnotesize
\setlength{\tabcolsep}{3pt}
\renewcommand{\arraystretch}{1.18}
\begin{tabularx}{\textwidth}{@{}>{\raggedright\arraybackslash}p{0.145\textwidth}>{\raggedright\arraybackslash}p{0.15\textwidth}>{\raggedright\arraybackslash}p{0.21\textwidth}>{\raggedright\arraybackslash}X>{\raggedright\arraybackslash}p{0.16\textwidth}@{}}
\toprule
Method & Plant class & Disturbance parameters & Principal condition & Regulation result\\
\midrule
\cite{Ding2007} & Nonlinear SISO & Constant, unknown & Strict nominal Lyapunov inequalities & Asymptotic rejection\\
\cite{FergusonWuOrtega2020} & PH & Constant; unknown-frequency case & PH-specific solvability conditions & Matched-disturbance suppression\\
\cite{HeHuang2026} & Nonlinear & Constant, unknown & Strict nominal decay & Asymptotic rejection without PE\\
\cite{RomeroNuno2026} & Underactuated mechanical PH & Constant unknown amplitudes and frequencies & IE/PE for identification; desired-output detectability & Exponential identification; asymptotic stabilization\\
\cite{StewartIoannou2026} & Linear time-varying MIMO & Time-varying amplitudes and frequencies & Regulator solvability, observability, small effective variation & Mean-square output smallness (adaptive case)\\
Proposed & Nonlinear MIMO, including PH & Bounded, time-varying; integral-rate classes & Nominal LaSalle condition; geometry; regional bound & $x\to0$, $u-d\to0$; extended PH structure\\
\bottomrule
\end{tabularx}
\end{table*}

\subsection{Port-Hamiltonian Systems}\label{sec:ph}
Consider the subclass of~\eqref{eq:plant} admitting the
port-Hamiltonian (PH) representation
\begin{equation}\label{eq:ph-plant}
 f(x)=[J(x)-R(x)]\nabla H(x),
\end{equation}
where $J=-J^\top$, $R=R^\top\succeq0$, and $H$ satisfies
Assumption~\ref{as:nominal} with $V_0=H$. Retain the controller
of Theorem~\ref{th:nonlinear} with $V_0=H$, and set
\begin{equation}\label{eq:ph-augmented}
\begin{gathered}
X=[x^\top,z^\top]^\top,\quad
H_a(X)=H(x)+\tfrac12 z^\top Pz,\\
\bar G(x)=\begin{bmatrix}G(x)\\N\end{bmatrix},\qquad
s=\bar G^\top\nabla H_a.
\end{gathered}
\end{equation}
Define
\begin{equation}\label{eq:ph-filter-matrices}
J_f=\tfrac12(MP^{-1}-P^{-1}M^\top),\quad
R_f=\tfrac12P^{-1}QP^{-1},
\end{equation}
and let $\mathcal J_a=\operatorname{blockdiag}(J,J_f)$ and
$\mathcal R_a=\operatorname{blockdiag}(R,R_f)$.
Since $(J_f-R_f)P=M$, the augmented plant satisfies
\begin{equation}\label{eq:ph-augmented-dynamics}
\dot X=(\mathcal J_a-\mathcal R_a)\nabla H_a
+\bar G\bigl(\Phi(r)\tilde\theta-Ks+\Psi\delta\bigr).
\end{equation}

\begin{theorem}\label{th:ph}\normalfont
Suppose the conditions of Theorem~\ref{th:nonlinear}
hold and the nominal dynamics have the PH form
\eqref{eq:ph-plant} with $V_0=H$. Define
\begin{equation}\label{eq:ph-total-energy}
\begin{aligned}
\zeta&=[X^\top,\tilde\theta^\top,\delta^\top,v^\top]^\top,\\
\mathcal H_e(\zeta)&=H_a(X)
+\tfrac12\tilde\theta^\top\Gamma^{-1}\tilde\theta
+\tfrac\mu2\delta^\top P\delta
+\tfrac12v^\top v,
\end{aligned}
\end{equation}
where $\mu>0$ satisfies
\begin{equation}\label{eq:ph-mu}
2\mu Q-\Psi^\top(t)K^{-1}\Psi(t)\succeq0,
\quad t\ge0.
\end{equation}
Let
\begin{equation}\label{eq:ph-couplings}
\Pi=\bar G\Phi(r)\Gamma,\qquad
\Lambda=\bar G\Psi(t)P^{-1},
\end{equation}
and introduce
$\mathcal F_a:=\mathcal J_a-\mathcal R_a-
\bar G K\bar G^\top$ and $L:=\Lambda/\mu$.

\emph{(a) Time-varying disturbance parameters:}
The extended closed-loop dynamics admit the exact representation
\begin{equation}\label{eq:ph-forced}
\dot\zeta=(\mathcal J_e-\mathcal R_e)\nabla\mathcal H_e
+\varepsilon_{\rm var}(t,\zeta),
\end{equation}
where
\begin{equation}\label{eq:ph-structure}
\mathcal J_e-\mathcal R_e=
\left[\begin{smallmatrix}
\mathcal F_a&\Pi&L\\
-\Pi^\top&0&0\\
0&0&(J_f-R_f)/\mu
\end{smallmatrix}\right]\oplus\Omega(t),
\end{equation}
and
\begin{equation}\label{eq:ph-variation}
\varepsilon_{\rm var}(t,\zeta)=
[0_{n+\nu}^\top,-\dot\theta^\top(t),
-(\dot T(t)v)^\top,0_\nu^\top]^\top.
\end{equation}

\emph{(b) Constant disturbance parameters:}
If the disturbance amplitudes and frequencies are unknown
constants, then $\varepsilon_{\rm var}=0$, and
\eqref{eq:ph-forced} reduces to the autonomous PH system
\begin{equation}\label{eq:ph-autonomous}
\dot\zeta=[\mathcal J_e(\zeta)-\mathcal R_e(\zeta)]
\nabla\mathcal H_e(\zeta).
\end{equation}
In both cases, the regulation properties of
Theorem~\ref{th:nonlinear} remain valid on its stated region
of admissible initial conditions.
\end{theorem}

\begin{proof}
The error dynamics are
\begin{equation}\label{eq:ph-error-dynamics}
\begin{aligned}
\dot{\tilde\theta}&=-\Gamma\Phi^\top(r)s-\dot\theta,\\
\dot\delta&=M\delta-\dot Tv,\qquad
\dot v=\Omega(t)v.
\end{aligned}
\end{equation}
Combining them with~\eqref{eq:ph-augmented-dynamics},
and using $(J_f-R_f)P=M$ and
$s=\bar G^\top\nabla H_a$, gives
\eqref{eq:ph-forced}--\eqref{eq:ph-variation}.
Writing $\mathcal F_e=\mathcal J_e-\mathcal R_e$,
set $\mathcal J_e=(\mathcal F_e-\mathcal F_e^\top)/2$ and
$\mathcal R_e=-(\mathcal F_e+\mathcal F_e^\top)/2$.
Then $\mathcal J_e=-\mathcal J_e^\top$ and
$\mathcal R_e=\mathcal R_e^\top$.
To establish $\mathcal R_e\succeq0$, note that the
$X$--$\delta$ cross terms can be completed into a square:
for any $y=[y_X^\top,y_\theta^\top,y_\delta^\top,
 y_v^\top]^\top$, write $d_y=P^{-1}y_\delta/\mu$ and
$h_y=\bar G^\top y_X-\tfrac12 K^{-1}\Psi d_y$.
Then
\begin{align*}
y^\top\mathcal R_e y={}&y_X^\top\mathcal R_a y_X
+h_y^\top Kh_y\\
&+\tfrac14 d_y^\top
(2\mu Q-\Psi^\top K^{-1}\Psi)d_y\ge0.
\end{align*}
Thus, part (a) is PH with an additional variation term.
For part (b), constant disturbance amplitudes and frequencies
imply constant $\mathcal A$, $\Omega$, $\theta$, $\Psi$, and $T$.
Hence $\dot\theta=\dot T=0$, so $\varepsilon_{\rm var}=0$.
Furthermore, $r=\delta+Tv$ is determined by $\zeta$,
and the matrix~\eqref{eq:ph-structure} has no explicit time
dependence. Thus~\eqref{eq:ph-autonomous} is autonomous.
Finally, the PH representation changes neither the controller
nor the closed-loop dynamics of Theorem~\ref{th:nonlinear};
that theorem directly yields $x(t)\to0$ and
$u(t)-d(t)\to0$ for the admissible initial conditions,
without requiring parameter-estimate convergence.
\end{proof}

\begin{remark}\label{rem:comparison}\normalfont
Table~\ref{tab:comparison} compares representative approaches.
Unlike the fixed-parameter sinusoidal models in
\cite{Ding2007,FergusonWuOrtega2020,HeHuang2026,RomeroNuno2026},
the present nonlinear multi-input design permits unknown
time-varying amplitudes and frequencies under
Assumption~\ref{as:disturbance}. For linear time-varying MIMO
plants, \cite{StewartIoannou2026} considers time-varying
parameters and proves mean-square output smallness in its
adaptive setting; the integrability assumptions used here
instead yield $x(t)\to0$ and $u(t)-d(t)\to0$, without claiming
that either variation class contains the other. In contrast to
the strict nominal Lyapunov conditions of
\cite{Ding2007,HeHuang2026}, Assumption~\ref{as:nominal}
allows non-strict dissipation with a LaSalle-type invariance
condition. The adaptive IDA-PBC method in
\cite{RomeroNuno2026} obtains exponential disturbance
identification under excitation conditions, whereas the
present rejection result requires neither persistent excitation
nor parameter-estimate convergence. The inverse-free Sylvester
construction is discussed in Remark~\ref{rem:nonlinear-features}.
Theorem~\ref{th:ph} further supplies an extended PH
representation, with a parameter-variation term that vanishes
when the disturbance parameters are constant. The regional
and global qualifications are specified in
Remark~\ref{rem:regional}.
\end{remark}

\section{Conclusions}\label{sec:conclusion}
An adaptive compensation method was developed for nonlinear
multi-input systems under matched multisinusoidal disturbances
with unknown, nonstationary amplitudes and frequencies.
A frozen-time Sylvester identity and stable-filter dynamics
allow the disturbance to be compensated using only
frequency-dependent adaptive coefficients. Under nominal
LaSalle-type invariance and input-coordinate compatibility,
the method guarantees asymptotic state regulation and
input-disturbance cancellation for admissible initial conditions,
without requiring persistent excitation or convergence of the
parameter estimates. For PH systems, the same controller
admits an extended energy representation with parameter-variation
forcing, which becomes autonomous for constant disturbance
parameters. The local and global scopes of the guarantees
are distinguished by the stated stability conditions.

\bibliographystyle{IEEEtran}
\bibliography{ref}

@book{Khalil2002,
  author    = {Hassan K. Khalil},
  title     = {Nonlinear Systems},
  edition   = {3},
  publisher = {Prentice Hall},
  address   = {Upper Saddle River, NJ, USA},
  year      = {2002},
  isbn      = {9780130673893}
}

@article{Thieme1992,
	author  = {H. R. Thieme},
	title   = {Convergence Results and a
	Poincar{\'e}-Bendixson Trichotomy
	for Asymptotically Autonomous
	Differential Equations},
	journal = {Journal of Mathematical Biology},
	volume  = {30},
	number  = {7},
	pages   = {755--763},
	year    = {1992},
	doi     = {10.1007/BF00173267}
}

@book{IoannouSun1996,
	author    = {Petros A. Ioannou and Jing Sun},
	title     = {Robust Adaptive Control},
	publisher = {Prentice-Hall},
	address   = {Upper Saddle River, NJ, USA},
	year      = {1996}
}

@book{HornJohnson2013,
	author    = {Roger A. Horn and Charles R. Johnson},
	title     = {Matrix Analysis},
	edition   = {2},
	publisher = {Cambridge University Press},
	year      = {2013}
}

@book{BerghLofstrom1976,
  author    = {J{\"o}ran Bergh and J{\"o}rgen L{\"o}fstr{\"o}m},
  title     = {Interpolation Spaces: An Introduction},
  series    = {Grundlehren der mathematischen Wissenschaften},
  volume    = {223},
  publisher = {Springer},
  address   = {Berlin, Germany},
  year      = {1976},
  doi       = {10.1007/978-3-642-66451-9}
}

@article{FrancisWonham1976,
  author  = {B. A. Francis and W. M. Wonham},
  title   = {The Internal Model Principle of Control Theory},
  journal = {Automatica},
  volume  = {12},
  number  = {5},
  pages   = {457--465},
  year    = {1976},
  doi     = {10.1016/0005-1098(76)90006-6}
}

@article{Ding2007,
  author  = {Zhengtao Ding},
  title   = {Asymptotic Rejection of Unknown Sinusoidal Disturbances in Nonlinear Systems},
  journal = {Automatica},
  volume  = {43},
  number  = {1},
  pages   = {174--177},
  year    = {2007},
  doi     = {10.1016/j.automatica.2006.08.006}
}

@misc{HeHuang2026,
  author        = {Changran He and Jie Huang},
  title         = {A Canonical Internal Model for Disturbance Rejection for a Class of Nonlinear Systems Subject to Trigonometric-Polynomial Disturbances},
  howpublished  = {arXiv preprint arXiv:2601.09471},
  year          = {2026},
  eprint        = {2601.09471},
  archivePrefix = {arXiv},
  primaryClass  = {math.OC},
  url           = {https://arxiv.org/abs/2601.09471}
}

@article{StewartIoannou2026,
  author  = {Jacob Stewart and Petros A. Ioannou},
  title   = {Rejection of Sinusoidal Disturbances With Unknown Slowly Time-Varying Parameters for {MIMO} Linear Time-Varying Systems},
  journal = {IEEE Transactions on Automatic Control},
  volume  = {71},
  number  = {9},
  pages   = {5725--5740},
  year    = {2026},
  doi     = {10.1109/TAC.2026.3682212}
}

@article{RomeroNuno2026,
  author  = {Jose Guadalupe Romero and Emmanuel Nu{\~n}o},
  title   = {Adaptive {IDA-PBC} for Underactuated Mechanical Systems With Unknown Time-Varying Disturbances},
  journal = {International Journal of Adaptive Control and Signal Processing},
  volume  = {40},
  number  = {7},
  pages   = {1401--1410},
  year    = {2026},
  doi     = {10.1002/acs.70076}
}

@article{FergusonWuOrtega2020,
  author  = {Joel Ferguson and Dongjun Wu and Romeo Ortega},
  title   = {On Matched Disturbance Suppression for Port-Hamiltonian Systems},
  journal = {IEEE Control Systems Letters},
  volume  = {4},
  number  = {4},
  pages   = {892--897},
  year    = {2020},
  doi     = {10.1109/LCSYS.2020.2994262}
}

@article{Wen2020,
  author  = {Xinyu Wen and Yuming Sun and Juan Wang and Xiuming Yao},
  title   = {Rejection of Time-Varying Frequency Sinusoidal Disturbance Using Refined Observer for a Class of Uncertain Systems},
  journal = {ISA Transactions},
  volume  = {100},
  pages   = {136--144},
  year    = {2020},
  doi     = {10.1016/j.isatra.2019.11.039}
}

@article{Han2026,
  author  = {Qi Han and Lei Wang and Lorenzo Marconi and Meng Zhang and Zhitao Liu and Hongye Su},
  title   = {An Internal Model-Based Approach for Adaptive Stabilization of Nonlinear Systems With Unknown Sinusoidal Parameters},
  journal = {Automatica},
  volume  = {190},
  pages   = {113072},
  year    = {2026},
  doi     = {10.1016/j.automatica.2026.113072}
}
\end{document}